\documentclass[11pt]{amsart}
\usepackage[letterpaper,margin=1in]{geometry}
\usepackage{amsmath,amssymb,mathtools}
\usepackage[colorlinks=true,linkcolor=blue,citecolor=blue,urlcolor=blue]{hyperref}
\usepackage{enumitem}
\usepackage{tikz}
\usetikzlibrary{arrows.meta,positioning,fit,calc,decorations.markings}
\usepackage{booktabs}
\usepackage{float}
\setlist{itemsep=1pt,topsep=2pt,parsep=0pt}
\theoremstyle{plain}
\newtheorem{theorem}{Theorem}
\newtheorem{lemma}{Lemma}
\newtheorem{corollary}{Corollary}
\theoremstyle{definition}
\newtheorem{definition}{Definition}

\definecolor{umeablue}{HTML}{2A4765}
\definecolor{umeagreen}{HTML}{AAB800}

\newcommand{\bits}{\{0,1\}}
\newcommand{\Ex}{\mathbb{E}}

\newcommand{\dmax}{\delta_{\max}}

\title[Into the Graph-Verse]{{\Large Into the Graph-Verse}\\[0.5ex] ${2n/3}$-Bit Preimage Resistance of the XOR Combiner of HAIFA-Like Hash Functions}
\author{Mustafa Khairallah}
\thanks{Ume\aa{} University, Ume\aa{}, Sweden. Email: \texttt{mustafa.khairallah@umu.se}}
\date{}

\begin{document}

\begin{abstract}
    In their seminal work in Eurocrypt 2015, Leurent and Wang showed that XORing two Merkle-Damgård (MD) hash functions weakens their preimage resistance. They showed an attack with complexity $\Tilde{O}(2^{5n/6})$ compression function queries. Since then, many improvements have been proposed, with the best known attack achieving complexity $\Tilde{O}(2^{3n/5})$. On the other hand, the best known proof for this construction comes from Hoch and Shamir in 2008 with a birthday bound.
    
    Interestingly, out of the proposed attacks, only the original Leurent and Wang attack applies to the HAIFA construction. HAIFA is a strengthened version of MD, where each compression function call also takes the size of the message processed up to that call. This makes the best known attack of complexity $\widetilde{O}(2^{5n/6})$, while the best known bound is the birthday indifferentiability bound. The gap between these two remained open.
    In this work, we study the problem in the ideal compression function and ideal cipher models. We prove that no attack on the preimage resistance of the XOR of two HAIFA hash functions exists with complexity lower than $O(2^{2n/3})$. This narrows the gap to the best known attack, and separates HAIFA from MD from the perspective of the XOR combiner.

    The main contribution of this work (beyond the new bound) is two ideas. The first is the layered graph representation of the query transcript, where internal states are represented by a sequence of bipartite graphs, the vertices of their graphs are connected to each other through a directed acyclic graph. These two types of graphs interact with each other in interesting ways that help the adversary. From the attack perspective, the adversary can be seen as a being navigating this universe of layered graphs, until it lands inside one layer that maximizes its advantage.

    The second idea is viewing a subset of the directed edges from one layer to the next as a graph homomorphism. The maximum average degree of each layer graph directly impacts the advantage if the adversary lands on that layer, and the adversary can increase the maximum average degree by finding collisions in the queries corresponding to that level. The core assumption that makes this line of reasoning work is that the queries in different layers are independent of other layers.
\end{abstract}

\maketitle

\section{Introduction}\label{sec:intro}

HAIFA is a framework for iterated hash functions proposed by Biham and Dunkelman~\cite{DBLP:journals/iacr/BihamD07a}. It follows a very similar structure to the seminal Merkle-Damgård (MD)~\cite{DBLP:conf/crypto/Merkle89a,DBLP:conf/crypto/Damgard89a} construction. In MD, the chaining value is updated as $h_i=C(h_{i-1},M_i)$, with the same compression function $C$ at every block. In HAIFA the compression function additionally receives the number of bits hashed so far and a salt:
\[
   h_i=C(h_{i-1},M_i,\texttt{\#bits},\texttt{salt}).
\]
With a fixed block length the block counter is exactly the position, so distinct positions use distinct inputs to $C$. In the ideal compression function model this means distinct positions get independent random functions, which is the fact the proof uses. The padding call uses $\texttt{\#bits}=0$.

In this paper, we shall abstract this construction to what we will refer to as a HAIFA-like hash function. We have a family of hash functions indexed by a counter $i$. The $i^{th}$ block of the message is absorbed by $h_i$:
Let $F$ and $G$ be two HAIFA-like hash functions with $n$-bit digests, and let $X(M)=F(M)\oplus G(M)$ be their XOR combiner. In the ideal compression function model the compression functions are independent random oracles indexed by the position, $f_i,g_i\colon\bits^n\times\bits^b\to\bits^n$ for $i\ge1$~\cite{DBLP:journals/iacr/BihamD07a}. We have abstracted away the salt as an identifier to the function, and \texttt{\#bits} as the block index. Given a target $Z\in\bits^n$, a preimage adversary needs to find a message $M$ such that $X(M)=Z$.

The best known attack on this problem is the interchange-structure attack of Leurent and Wang with complexity $\Tilde{O}(2^{5n/6})$ \cite{DBLP:conf/eurocrypt/LeurentW15}. The later attacks of Dinur, Bao et al. and Bonnetain et al. reduce the complexity $\Tilde{O}(2^{3n/5})$ \cite{DBLP:conf/eurocrypt/Dinur16,DBLP:conf/crypto/Bao00G17,DBLP:journals/joc/BaoDGLW20,DBLP:conf/crypto/BonnetainBLS24}. They use iterated functional graphs. This makes the improvements applicable only to MD, where the same compression function is used at every position. For HAIFA, $2^{5n/6}$ is the best known attack. The best known bound was the birthday indifferentiability bound of Hoch and Shamir \cite{DBLP:conf/icalp/HochS08}.

For every target $Z$ and every deterministic adaptive adversary making at most $Q$ distinct queries, we prove that the probability of finding a preimage is upper-bounded by
$$
\frac{Q}{2N}+\frac{11\,Q^2(Q-1)}{24N^2}.
$$
With $N=2^n$, and at $Q=2^{(2/3-\varepsilon)n}$ this is $2^{-\Omega(n)}$. We also show that the same security is attained if the compression function is built using Davies-Meyer (DM) in the ideal cipher model.

\section{Main Result}

\begin{theorem}\label{thm}
For every deterministic adaptive adversary making at most $Q$ distinct queries (including the queries needed to verify its output),
\begin{multline*}
   \Pr[\mathcal{A}^{f_i,g_i}\Rightarrow M\land F(M)\oplus G(M)=Z]\leq \Pr[T_Q\text{ induces a preimage of }Z]\\
   \le\;\frac{Q}{2N}+\frac{Q^2(Q-1)}{8N^2}+\frac{Q(Q-1)(Q-2)}{3N^2}
   \;\le\;\frac{Q}{2N}+\frac{11\,Q^2(Q-1)}{24N^2}.
\end{multline*}
\end{theorem}

\section{Proof Overview}

The adversary $\mathcal{A}$ can adaptively make queries to two families of random oracles $f_i$ and $g_i$ for $i\geq 1$.
$\mathcal{A}$ never repeats queries to the same oracle. At the beginning of the game $\mathcal{A}$ is given a target $Z$. 
The challenger stores every query $\mathcal{A}$ makes to the oracles in a transcript. $T_t$ is the transcript after the $t^{th}$ query. At the end of the game, $\mathcal{A}$ outputs a message $M$. The challenger checks that all the queries needed to hash $M$ are in the transcript, and if not it adds the missing queries to the transcript.

We shall call this final transcript $T_Q$ and the transcript after the $t^{th}$ query $T_t$. It is clear that in this game, $M$ is a preimage of $Z$ if and only if $X(M)=Z$, and all the queries needed to hash $M$ are in $T_Q$. We call this condition $T_Q$ induces a preimage of $Z$, or $T_Q$ induces $Z$ for short.

The game we are considering is a single-stage information-theoretic game. $\mathcal{A}$ is unrestricted and the cost is measured in the number of oracle queries. We also assume that either:
\begin{enumerate}
    \item $\mathcal{A}$ does not know anything about the oracles before $Z$ is revealed.
    \item If $\mathcal{A}$ has made some queries to any of the oracles before $Z$ is revealed, $Z$ is sampled by the challenger independently of $\mathcal{A}$'s queries.
\end{enumerate}
Besides, a feature of being a single-stage game is that all the queries $\mathcal{A}$ makes are in $T_Q$. $Z$ is assumed to be chosen independently of the oracles. This is everywhere-preimage resistance if $Z$ is chosen arbitrarily, and range-oriented preimage resistance if $Z$ is chosen uniformly at random. However, one can also consider domain-oriented preimage resistance, where the challenger chooses a secret message $M'$, and reveals its hash $Z=X(M')$. As long as $\mathcal{A}$'s queries are independent of $M'$. Our results can be easily extended to this type of preimage resistance, up to the probability that the adversary guesses one of the corresponding queries.
With these caveats, we can focus on proving an upper bound to the event:
\[
T_Q\text{\ induces\ a\ preimage\ of\ }Z.
\]
\begin{figure}
    \centering
\begin{tikzpicture}[
  font=\small,
  nd/.style={circle, draw=umeablue, fill=white, inner sep=0pt, minimum size=7pt},
  fv/.style={nd, fill=umeablue!18},
  gv/.style={nd, draw=umeagreen!85!black, fill=umeagreen!28},
  marr/.style={-{Stealth[length=4.5pt]}, line width=0.9pt, draw=umeablue,
    postaction={decorate},
    decoration={markings, mark=at position 0.55 with {\arrow{Stealth[length=3.8pt]}}}},
  sarr/.style={-, line width=1.8pt, draw=black!75},
  lab/.style={font=\scriptsize, inner sep=1.5pt},
  qlab/.style={font=\scriptsize, fill=white, inner sep=1pt},
  hdr/.style={font=\small\bfseries, text=black!80}
]
% ============ layer planes: tall cards, vertical sides, 45-deg top/bottom, right edge shifted up ============
% in-plane coords (u,v): page = (x_i + u, v + u),  u in [0,1.4], v in [0,3.4]
% every layer: G partition (olive) on the left, F partition (blue) on the right

\foreach \i/\x in {0/0, 1/4.8, 2/9.6} {
  \fill[gray!12] (\x,0.5) -- (\x+1.4,1.9) -- (\x+1.4,5.3) -- (\x,3.9) -- cycle;
  \draw[gray!55, line width=0.9pt] (\x,0.5) -- (\x+1.4,1.9) -- (\x+1.4,5.3) -- (\x,3.9) -- cycle;
  \node[hdr] at (\x+0.5, 0.18) {$S_{\i}$};
}

% ============ nodes on the plane faces ============
\node[fv] (IVF) at (0.95, 3.75) {};
\node[lab, above left=1pt of IVF] {$IV_F$};
\node[gv] (IVG) at (0.35, 1.75) {};
\node[lab, below left=1pt of IVG] {$IV_G$};
%% layer 1: F side a, a' ; G side b
\node[fv] (a)  at (5.90, 4.10) {};
\node[fv] (ap) at (5.90, 3.40) {};
\node[gv] (b)  at (5.15, 1.70) {};
%% layer 2: F side c, c' ; G side d, d'
\node[fv] (c)  at (10.70, 4.10) {};
\node[fv] (cp) at (10.70, 2.85) {};
\node[gv] (d)  at (9.95, 2.95) {};
\node[gv] (dp) at (9.95, 1.70) {};
% ============ pair edges (S_i): S_0, S_1 = path a-b-a', S_2 = path c-d-c'-d' ============
\draw[sarr] (IVF) -- (IVG);
\draw[sarr] (a) -- (b);
\draw[sarr] (ap) -- (b);
\draw[sarr] (c) -- (d);
\draw[sarr] (cp) -- (d);
\draw[sarr] (cp) -- (dp);
% ============ query arcs across the gaps ============
\draw[marr] (IVF) to[out=12,in=168,looseness=1.05] node[qlab, pos=0.45, above] {$m_0$} (a);
\draw[marr] (IVF) to[out=-3,in=177,looseness=1.0]   node[qlab, pos=0.55, below] {$m_0'$} (ap);
\draw[marr] (IVG) to[out=10,in=172,looseness=1.0]   node[qlab, pos=0.55, above] {$m_0$} (b);
\draw[marr] (IVG) to[out=-25,in=-152,looseness=1.15] node[qlab, pos=0.55, below] {$m_0'$} (b);
\draw[marr] (a)   to[out=12,in=168,looseness=1.05] node[qlab, pos=0.5, above] {$m_1$} (c);
\draw[marr] (ap)  to[out=18,in=150,looseness=1.1]  node[qlab, pos=0.5, above] {$m_1$} (cp);
\draw[marr] (ap)  to[out=-25,in=-150,looseness=1.1] node[qlab, pos=0.72, below] {$m_1'$} (cp);
\draw[marr] (b)   to[out=15,in=-155,looseness=1.15] node[qlab, pos=0.3, above] {$m_1$} (d);
\draw[marr] (b)   to[out=-12,in=-168,looseness=1.0] node[qlab, pos=0.5, below] {$m_1'$} (dp);
\end{tikzpicture}
    \caption{
The layered graph of a transcript $T$ with $3$ layers as an example.
}
    \label{fig:layered-graph}
\end{figure}
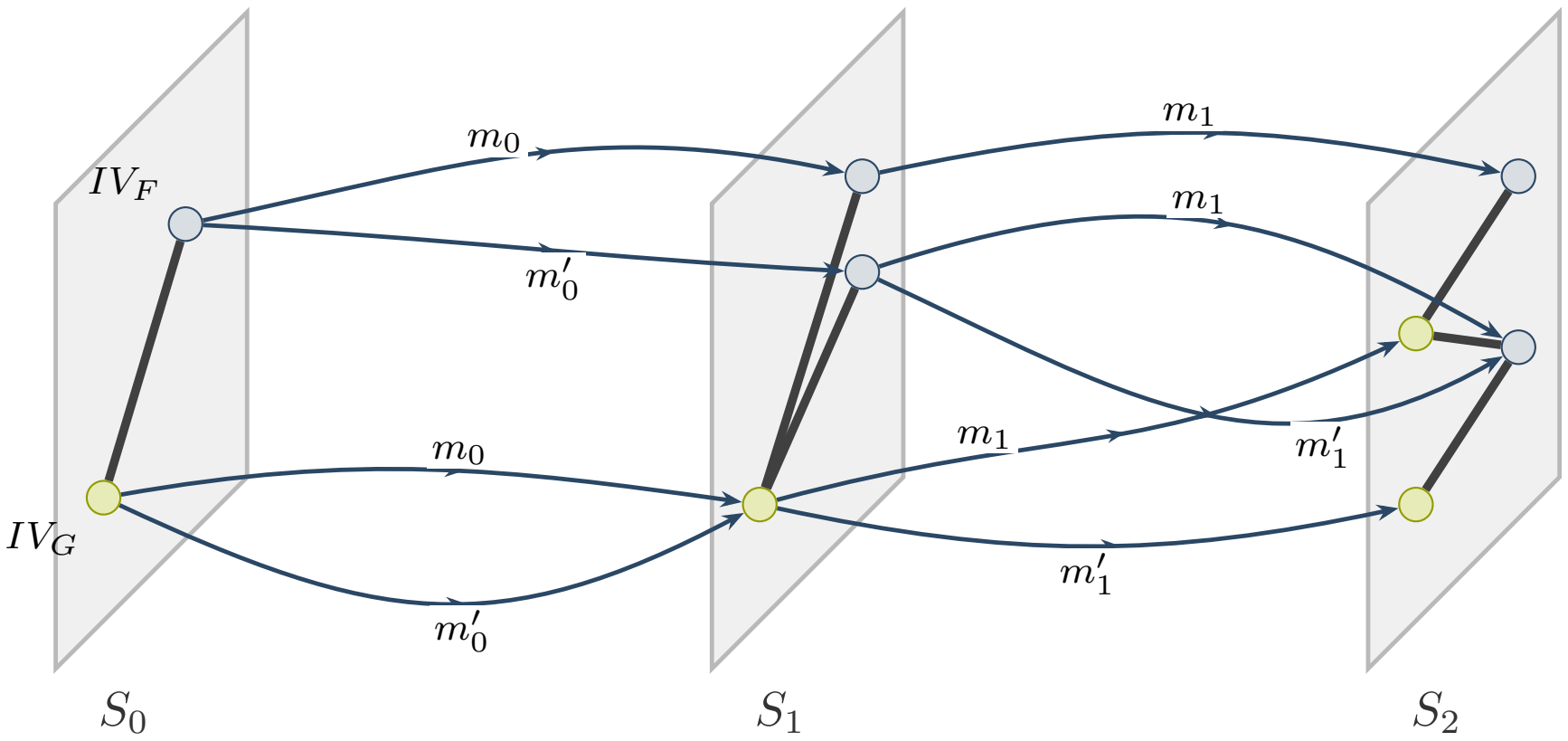

Once the $t^{th}$ query has been made, one can speak of the prefix transcript $T_t$ and its layered graph representation.
A layered graph can be informally understood as follows. For every message length of $i$ blocks, which states can be reached from the initial values $IV_F$ and $IV_G$ by a sequence of $i$ message blocks. Layer $i$ of the graph corresponds to message length $i$, and its vertex set is $F_i \sqcup G_i$, where $F_i$ contains the states at level $i$ that appear as the output of a query to $f_i$ or as the input of a query to $f_{i+1}$, similarly for $G_i$. Every query to $f_i$ (resp. $g_i$) is represented by a directed edge from $F_{i-1}$ to $F_i$, respectively from $G_{i-1}$ to $G_i$, and the edge is labeled by the message block used in the query. A state in $F_i$ is reachable if there is a directed path to it from $IV_F$, and a state in $G_i$ is reachable if there is a directed path to it from $IV_G$. These paths can only go through the directed edges that correspond to queries, not through the undirected edges within each layer. In other words, a path that makes a state reachable must only use $F$-type vertices or $G$-type vertices. A pair $(a,b)\in F_i\times G_i$ is called a \emph{simultaneously reachable pair} if there is a path from $IV_F$ to $a$ and a path from $IV_G$ to $b$ that carry the same sequence of block labels. We write $S_i$ for the set of simultaneously reachable pairs at level $i$, and $S_0=\{(IV_F,IV_G)\}$. Equivalently, $(a,b)\in S_i$ if there is a block sequence $m_0,\ldots,m_{i-1}$ such that the two lanes, starting from $IV_F$ and $IV_G$ and using the queries in $T_t$, reach $a$ and $b$. The transcript $T_t$ induces $Z$ exactly when there are a level $\ell$, a block $\beta$ and a pair $(a,b)\in S_\ell$ such that the finalisation queries $f^*_{\ell+1}(a,\beta)$ and $g^*_{\ell+1}(b,\beta)$ are in $T_t$ and their answers XOR to $Z$.
An example of the first three layers of a layered graph is depicted in Figure~\ref{fig:layered-graph}.

The layered graph can be decomposed into two separate graphs: a Directed Acyclic Graph (DAG) that includes only the directed query edges, and a sequence of undirected bipartite graphs, where each edge represents a simultaneously reachable pair. In the DAG, a vertex at level $i\geq 1$ can have multiple directed edges going or out of it, making its indegree or outdegree $>1$, respectively. More generally, two directed edges that start at the same level can share the same start vertex, end vertex, or label. They cannot share all three, as that would amount to a repeated query and is encoded using a single edge. While a vertex having indegree $>1$ is possible, constructing one using oracle queries is non-trivial. Such a vertex would amount to colliding oracle queries. The probability of finding two colliding queries at the output of a random oracle with $Q'$ queries is upper bounded by $(Q')^2/N$ where $N$ is the size of the oracle's output space. Getting many collisions is a significantly harder task.

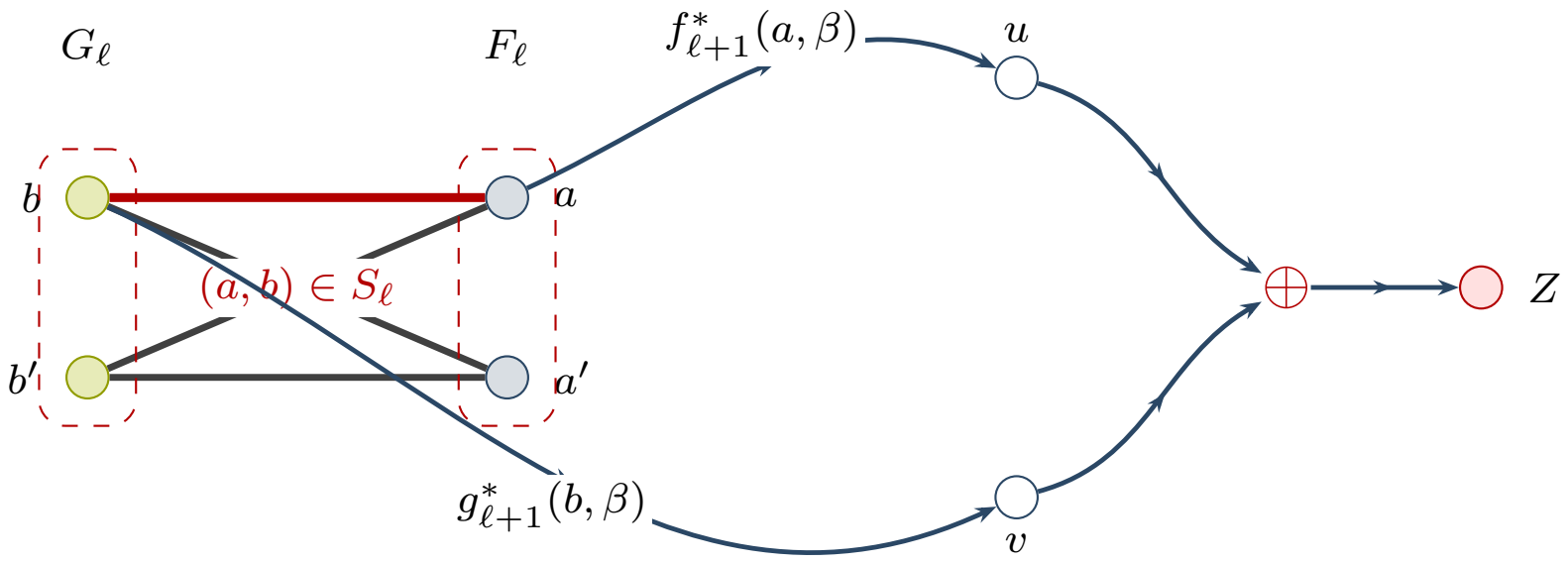
\begin{figure}
    \centering
    \begin{tikzpicture}[
  font=\small,
  gv/.style={circle, draw=umeagreen!85!black, fill=umeagreen!28, inner sep=0pt, minimum size=8pt},
  fv/.style={circle, draw=umeablue, fill=umeablue!18, inner sep=0pt, minimum size=8pt},
  ans/.style={circle, draw=umeablue, fill=white, inner sep=1.5pt, minimum size=8pt},
  sarr/.style={-, line width=1.3pt, draw=black!75},
  harr/.style={-, line width=1.7pt, draw=red!70!black},
  marr/.style={-{Stealth[length=4pt]}, line width=0.9pt, draw=umeablue,
    postaction={decorate},
    decoration={markings, mark=at position 0.55 with {\arrow{Stealth[length=3.6pt]}}}},
  lab/.style={font=\scriptsize, inner sep=1.5pt},
  qlab/.style={font=\scriptsize, fill=white, inner sep=1pt}
]
% ============ layer l bipartite graph ============
\node[lab] at (0, 3.2) {$G_\ell$};
\node[lab] at (2.8, 3.2) {$F_\ell$};
\node[gv] (b)  at (0, 2.2) {};
\node[gv] (bp) at (0, 1.0) {};
\node[fv] (a)  at (2.8, 2.2) {};
\node[fv] (ap) at (2.8, 1.0) {};
\node[lab, left=3pt of b]  {$b$};
\node[lab, left=3pt of bp] {$b'$};
\node[lab, right=3pt of a]  {$a$};
\node[lab, right=3pt of ap] {$a'$};
\draw[harr] (a) -- (b);
\draw[sarr] (a) -- (bp);
\draw[sarr] (ap) -- (b);
\draw[sarr] (ap) -- (bp);
% boxes A and B
\node[draw=red!70!black, dashed, rounded corners=5pt, inner sep=5pt, fit=(a)(ap)] (A) {};
\node[draw=red!70!black, dashed, rounded corners=5pt, inner sep=5pt, fit=(b)(bp)] (B) {};
\node[lab, text=red!70!black, fill=white, inner sep=1.5pt] at (1.4, 1.6) {$(a,b)\in S_\ell$};
% ============ finalisation queries and answers ============
\node[ans] (u) at (6.2, 3.0) {};
\node[lab, above=1pt of u] {$u$};
\node[ans] (v) at (6.2, 0.2) {};
\node[lab, below=1pt of v] {$v$};
\draw[marr] (a) to[out=25,in=155] node[qlab, above] {$f^*_{\ell+1}(a,\beta)$} (u);
\draw[marr] (b) to[out=-25,in=-155] node[qlab, below] {$g^*_{\ell+1}(b,\beta)$} (v);
% ============ the XOR ============
\node[font=\large, text=red!70!black, inner sep=0pt, outer sep=0pt] (xor) at (8.0, 1.6) {$\oplus$};
\node[fv, draw=red!70!black, fill=red!12] (Z) at (9.3, 1.6) {};
\node[lab, right=3pt of Z] {$Z$};
\draw[marr] (u) to[out=-15,in=150] (xor);
\draw[marr] (v) to[out=15,in=-150] (xor);
\draw[marr] (xor) -- (Z);
% ============ formulae ============
\end{tikzpicture}
    \caption{An Example of Two Finalization Queries That Lead to a Preimage}
    \label{fig:final}
\end{figure}

Why do we care about collisions when studying preimage resistance? That is an interesting question and is central to what we are looking for in the proof. Before we go any further, consider what happens during finalization. Ignore the ordering of queries for a moment. Consider the layer graph at level $l$. We can take any $F$-type reachable state with a block $\beta$ that is compatible with being a finalization block, i.e. has the right encoding as the last block of a padded message, and query $f^*_{l+1}$. We can also take a $G$-type reachable state from the same layer graph with $\beta$ and query $g^*_{l+1}$. If the XOR sum of the answers to these two queries is $Z$, and the two vertices we picked form a simultaneously reachable pair, then we have found a preimage. Let the first vertex be $a$ and the second be $b$, as depicted in Figure~\ref{fig:final}. In Figure~\ref{fig:final}, we can see that $a$ is also part of a second simultaneously reachable pair, alongside $b'$. By querying $(b',\beta)$ as well, we test two candidates with only $3$ queries (instead of $4$). In fact, in the example in Figure~\ref{fig:final}, we can make $4$ queries (instead of $8$ queries as one may naively expect) with $\beta$, and end up testing $4$ candidates in the process. This idea is one of the fundamental ideas behind the attack of Leurent and Wang~\cite{DBLP:conf/eurocrypt/LeurentW15}. More generally, consider a subgraph $S$ of the layer graph at level $l$. Let $A$ be the set of its $F$-type vertices, and $B$ be the set of its $G$-type vertices. We can make $|A|+|B|$ queries with the same suffix, and end up testing $|S\cap A\times B|$ candidates.
The ratio
$$
\frac{|S\cap (A\times B)|}{|A|+|B|}
$$
is basically the ratio between the number of edges of the subgraph and its vertices. This ratio is related to a fundamental graph property, the average degree of $S$ (the ratio is half the average degree of $S$). A rational adversary would pick the subgraph that maximizes this ratio, i.e., the subgraph with the maximum average degree. We will refer to half the maximum average degree of the sequence of layer graphs as $\delta_{\max}$, and define it as half the maximum average degree over all the possible subgraphs of any layer graph. Such subgraphs form a finite set, and their degrees form a finite set of rational numbers that has a maximum. Thus, the main task of the proof would be to answer the following question:
\begin{center}
    \textit{Given an adversary that makes $Q$ queries, can we derive an upper bound on (the expected value of) $\delta_{\max}$?}
\end{center}
This task is divided into four steps.
\paragraph{Lemma~\ref{lem:id}:} Every time an adversary makes a $t^{th}$ query, a transcript $T_{t-1}$ is amended with the new query to $T_t$. We define two events:
$$
T_t\text{\ induces\ } Z
$$
and
$$
T_{t-1}\text{\ induces\ } Z.
$$
Further, we define a variable $g_t$. Upon fixing the transcript $T_{t-1}$, the $t^{th}$ query of the adversary is determined. $g_t=0$ if ($T_{t-1}\text{\ induces\ } Z$) is true. Otherwise, $g_t$ is the number of answers to the $t^{th}$ query that would make ($T_t\text{\ induces\ } Z$) true. For a given value of transcript $T_{t-1}$ that does not induce $Z$, the probability that $T_t\text{\ induces\ } Z$ is $g_t/N$. By summing over all queries and averaging over all possible $T_{t-1}$, we get that the upper bound on the probability that a transcript $T_Q$ induces $Z$ is
$$
\frac1N\,\Ex\bigl[\sum_{t\le Q}g_t\bigr]
$$

\paragraph{Lemma~\ref{lem:source}:} Without loss of generality, let the $t^{th}$ query be an $F$-query at level $i$. We say a vertex $v_f$ in $T_{t-1}$ is a sink if there exists a query $f^*_{l+1}(v_f,\beta)$ for some $l$ and $\beta$, and a query $g^*_{l+1}(v_g,\beta)$ for some $v_g$, such that $f^*_{l+1}(v_f,\beta)\oplus g^*_{l+1}(v_g,\beta)=Z$, and there is a path from level $i$ to $v_f$.
A sink can have multiple such paths, and we pick one of them. If only one such path existed, then each sink would have one corresponding source. In other words, the number of sinks and sources would be equal. However, there may be sources that get lost in this argument, since they can be sources to a sink for which we picked a different source. Thus, the overall bound is the number of sources we picked, i.e., the number of sinks, and the number of paths that merge with our chosen paths somewhere but were not picked. This is an upper bound, since the sources of these lost paths may have other paths to connect to other sinks.

\paragraph{Lemma~\ref{lem:perquery}:} Assume $T_{t-1}$ does not induce $Z$. Note that depending the value of the $t^{th}$ query input, and whether it can be viewed as a padded final message block, the same query may be both an internal query and a final query. Thus, $g_t:=g^{\mathrm{int}}_t+g^{\mathrm{fin}}_t$. $g^{\mathrm{int}}_t$ is upper bounded by the number of sources corresponding to the query. 

If the query is a good finalisation query, the other finalisation query is already in the transcript, and its answer is forced to be $Z\oplus u$. So the pair $(a,b)$ of the two query inputs is an edge of $S_\ell$, with both endpoints queried at the same block $\beta$. Different good answers give different pairs, so the number of good answers is at most the number of edges of $S_\ell$ with queried values $A_{\ell,\beta}\times B_{\ell,\beta}$. Summing over $t$, this is at most $Q\,\delta_{\max}$, the quantity we were after. This term corresponds to the meet in the middle step over the finalization functions in Leurent and Wang's attack~\cite{DBLP:conf/eurocrypt/LeurentW15}.

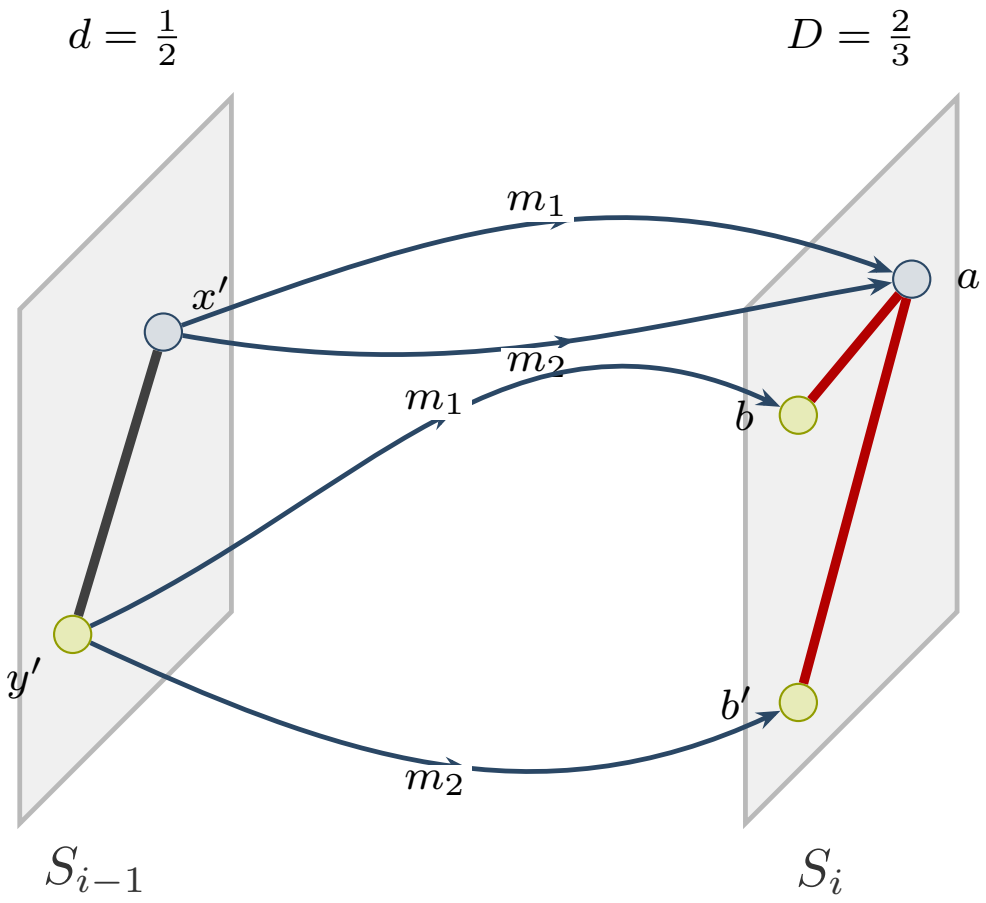
\begin{figure}
    \centering
\begin{tikzpicture}[
  font=\small,
  nd/.style={circle, draw=umeablue, fill=white, inner sep=0pt, minimum size=7pt},
  fv/.style={nd, fill=umeablue!18},
  gv/.style={nd, draw=umeagreen!85!black, fill=umeagreen!28},
  marr/.style={-{Stealth[length=4.5pt]}, line width=0.9pt, draw=umeablue,
    postaction={decorate},
    decoration={markings, mark=at position 0.55 with {\arrow{Stealth[length=3.8pt]}}}},
  sarr/.style={-, line width=1.8pt, draw=black!75},
  harr/.style={-, line width=1.8pt, draw=red!70!black},
  lab/.style={font=\scriptsize, inner sep=1.5pt},
  qlab/.style={font=\scriptsize, fill=white, inner sep=1pt},
  hdr/.style={font=\small\bfseries, text=black!80}
]
% ============ layer planes ============
\foreach \x/\t in {0/{$S_{i-1}$}, 4.8/{$S_i$}} {
  \fill[gray!12] (\x,0.5) -- (\x+1.4,1.9) -- (\x+1.4,5.3) -- (\x,3.9) -- cycle;
  \draw[gray!55, line width=0.9pt] (\x,0.5) -- (\x+1.4,1.9) -- (\x+1.4,5.3) -- (\x,3.9) -- cycle;
  \node[hdr] at (\x+0.5, 0.18) {\t};
}
% ============ nodes ============
\node[fv] (xp) at (0.95, 3.75) {};
\node[lab, above right=0pt and 1pt of xp] {$x'$};
\node[gv] (yp) at (0.35, 1.75) {};
\node[lab, below left=0pt and 1pt of yp] {$y'$};
\node[fv] (a)  at (5.90, 4.10) {};
\node[lab, right=3pt of a] {$a$};
\node[gv] (b)  at (5.15, 3.20) {};
\node[lab, left=3pt of b] {$b$};
\node[gv] (bp) at (5.15, 1.30) {};
\node[lab, left=3pt of bp] {$b'$};
% ============ edges of S_{i-1} and S_i ============
\draw[sarr] (xp) -- (yp);
\draw[harr] (a) -- (b);
\draw[harr] (a) -- (bp);
% ============ queries ============
\draw[marr] (xp) to[out=20,in=160,looseness=1.05] node[qlab, above] {$m_1$} (a);
\draw[marr] (xp) to[out=-10,in=190,looseness=1.0]  node[qlab, below] {$m_2$} (a);
\draw[marr] (yp) to[out=25,in=155,looseness=1.05] node[qlab, above] {$m_1$} (b);
\draw[marr] (yp) to[out=-25,in=-155,looseness=1.0] node[qlab, below] {$m_2$} (bp);
% ============ annotations ============
\node[lab] at (0.7, 5.7) {$d=\tfrac12$};
\node[lab] at (5.5, 5.7) {$D=\tfrac23$};
\end{tikzpicture}
    \caption{An example of a collision causing a degree increase.}
    \label{fig:collisions}
\end{figure}

\paragraph{Lemma~\ref{lem:exp}:} Before $\mathcal{A}$ makes any queries, $\delta_{\max}=1/2$, since the graph consists of only one layer with two vertices and one edge, the initial state. It should be clear now that $\delta_{\max}$ can only increase if a collision occurs at some level $i\geq 1$. Let $\delta(S_i)$ be the maximum $\delta$ at level $i$ for a given transcript. We can show that $\delta(S_i)$ is at most $\delta(S_{i-1})$ plus a quarter of the number of collisions at level $i$. Each reachable vertex at level $i$ has indegree of at least $1$. Each colliding arc to the same vertex keeps an edge but removes a vertex, so to speak. Think of this as a graph homomorphism. It maintains the adjacency (edges) but can lose information about the vertices. An example of this phenomenon is depicted in Figure~\ref{fig:collisions}. Let $\delta(S_i)$ be witnessed by a subgraph of $v$ vertices and $\delta(S_i)v$ edges. Each of these edges is the image of an edge of $S_{i-1}$ at some block $m$, and the preimage at a fixed $m$ has density at most $\delta(S_{i-1})$. The number of queried inputs feeding the $v$ vertices is at most $v+C_i$, where $C_i$ is the number of collisions at the $i^{th}$ level: one input per distinct answer on each side, plus one extra input for every collision. Hence $\delta(S_i)v\le\delta(S_{i-1})(v+C_i)$. If $\delta(S_i)\le\delta(S_{i-1})$, we are done. Otherwise, the subgraph has at most $|A|\times|B|\le v^2/4$ edges, so $\delta(S_i)v\le v^2/4$ forces $v\ge4\delta(S_i)$. We can then show that $\delta(S_i)\leq \delta(S_{i-1})+C_i/4$. Summing over $i$, we get $\delta_{\max}\leq 1/2 + C(T_Q)/4$, where $C(T_Q)$ is the total number of collisions. The expectation of the total number of collisions and the number of sinks in any transcript $T_t$ are upper bounded by $O(t^2/2^n)$.
The rest of the proof is just substitution of these sub-results to get the final bound.

\section{Setting}\label{sec:setting}

\begin{definition}[Ideal function model]\label{def:model}
Fix integers $n,b,Q\ge1$, $N:=2^n$, and $IV_F,IV_G\in\bits^n$. In the ideal function model, the compression functions are independent random oracles. For each position $i\ge1$ there are two oracles
\[
   f_i,\ g_i\colon \bits^n\times\bits^b\to\bits^n .
\]
Finalisation calls use two further families of independent random oracles
\[
   f^*_i,\ g^*_i\colon \bits^n\times\bits^b\to\bits^n,\qquad i\ge1,
\]
independent of the functions $f_i,g_i$ and of each other. Two queries to different positions, or to different lanes at the same position, receive independent and uniformly random answers. For the HAIFA-like construction the position $i$ is part of the index, i.e. a counter. 
\end{definition}

\begin{definition}[Hash and combiner]\label{def:hash}
For a padded message $M$ with blocks $m_0,\dots,m_{\ell-1},\beta\in\bits^b$ put
\[
   x_0:=IV_F,\quad x_{j+1}:=f_{j+1}(x_j,m_j)\ (0\le j<\ell),\quad F(M):=f^*_{\ell+1}(x_\ell,\beta),
\]
and $y_0:=IV_G$, $y_{j+1}:=g_{j+1}(y_j,m_j)$, $G(M):=g^*_{\ell+1}(y_\ell,\beta)$. 
The combiner is $X(M):=F(M)\oplus G(M)$.
\end{definition}

\begin{definition}[Adversary and transcript]\label{def:adv}
The adversary $\mathcal{A}$ is deterministic and adaptive. Its $t$-th query $q_t$ is a function of the answers to $q_1,\dots,q_{t-1}$. Each query is one of $f_i(x,m)$, $g_i(y,m)$, $f^*_i(x,m)$ or $g^*_i(y,m)$, and $q_t$ differs from the earlier queries. After at most $Q$ queries, $\mathcal{A}$ outputs a message $M$. Its transcript $T_Q$ is the set of query--answer pairs. Write $\mathcal{A}^{f_i,g_i}\Rightarrow M$ for the event that, querying the functions $f_i,g_i$, the adversary outputs $M$.
\end{definition}

\begin{definition}[Induces a preimage]\label{def:induces}
A transcript $T$ \emph{induces a preimage of $Z$} if there is a message $M$, with padded blocks $m_0,\dots,m_{\ell-1},\beta\in\bits^b$, such that, with $x_0:=IV_F$, $y_0:=IV_G$, $x_{j+1}:=f_{j+1}(x_j,m_j)$, $y_{j+1}:=g_{j+1}(y_j,m_j)$, all queries $f_{j+1}(x_j,m_j)$, $g_{j+1}(y_j,m_j)$ ($0\le j<\ell$) and $f^*_{\ell+1}(x_\ell,\beta)$, $g^*_{\ell+1}(y_\ell,\beta)$ occur in $T$ and $f^*_{\ell+1}(x_\ell,\beta)\oplus g^*_{\ell+1}(y_\ell,\beta)=Z$.
\end{definition}

\begin{definition}[Everywhere preimage]\label{def:epre}
For every target $Z\in\bits^n$ and every adversary $\mathcal{A}$ making at most $Q$ queries,
\[
   \Pr\bigl[\mathcal{A}^{f_i,g_i}\Rightarrow M\ \wedge\ X(M)=Z\bigr]\;\le\;\varepsilon(Q),
\]
where the probability is over the independent random functions $f_i,g_i,f^*_i,g^*_i$. The target is fixed before the oracles are drawn, and the bound is required for every $Z$.
\end{definition}
The notion is the everywhere preimage resistance of Rogaway and Shrimpton. 

\begin{definition}[Preimage]\label{def:pre}
For every adversary $\mathcal{A}$ making at most $Q$ queries,
\[
   \Pr\bigl[\mathcal{A}^{f_i,g_i}\Rightarrow M'\ \wedge\ X(M')=X(M)\bigr]\;\le\;\varepsilon(Q),
\]
where $M$ is a uniformly random padded message of a fixed length, independent of the random functions $f_i,g_i,f^*_i,g^*_i$ and not given to the adversary, and the probability is over $M$ and the functions $f_i,g_i,f^*_i,g^*_i$.
\end{definition}

The theorem below proves everywhere preimage resistance, and can be easily extended to preimage for sufficiently large $M$.

\section{Proof}

Throughout the proof, $Q$ counts every query the adversary makes, including the queries needed to
verify its output. If the adversary outputs a message $M$ with $\ell$ blocks before
$\beta$, the $2(\ell+1)$ queries of $M$ are counted in $Q$ as follows: the queries
already made are reused and the missing ones are appended to the transcript. With this assumption,
the event that the adversary has found a preimage of $Z$ implies the event that
$T_Q$ \emph{induces a preimage of $Z$}. This already proves the first inequality of the theorem.

For a transcript $T$ and level $i$ let $q_i^f,q_i^g$ count the distinct queries of $T$ to
$f_i,g_i$ and $r_i^f,r_i^g$ the distinct answers among them. Let
$C_i:=(q_i^f-r_i^f)+(q_i^g-r_i^g)$, $C(T):=\sum_iC_i$ and
$C_F(T):=\sum_i(q_i^f-r_i^f)$.
Let
\[
\begin{aligned}
   H(T):=\#\bigl\{(\ell,\beta,a,b):\ & f^*_{\ell+1}(a,\beta),\,g^*_{\ell+1}(b,\beta)\in T,\\
   & f^*_{\ell+1}(a,\beta)\oplus g^*_{\ell+1}(b,\beta)=Z\bigr\},
\end{aligned}
\]
the number of pairs $(a,b)$ at block $\beta$ and length $\ell$ in $T$ that have the potential to lead to a valid preimage.
This definition does not take into account whether the pair is reachable in $T$ or not.
Finally, for $t\ge1$,
$g_t:=\bigl|\{u\in\bits^n: T_{t-1}\cup\{(q_t,u)\}\text{ induces }Z\}\bigr|$ if $T_{t-1}$
does not induce, and $g_t:=0$ otherwise. An answer $u$ with $T_{t-1}\cup\{(q_t,u)\}$ inducing
$Z$ is called \emph{good}.

\begin{lemma}\label{lem:id}
$\Pr[T_Q\text{ induces }Z]=\frac1N\,\Ex\bigl[\sum_{t\le Q}g_t\bigr]$.
\end{lemma}
\begin{proof}
For $t\ge1$ let
\[
   G_t:=\{u\in\bits^n:\ T_{t-1}\cup\{(q_t,u)\}\text{ induces a preimage of }Z\}.
\]
$\text{ induces a preimage of }Z$ can also be written as $\text{ induces }Z$ for short.
Splitting
the event that $T_t$ induces $Z$ according to whether $T_{t-1}$ already does,
\[
\begin{aligned}
   &\Pr[T_t\text{ induces }Z]-\Pr[T_{t-1}\text{ induces }Z]\\
   &\qquad=\Pr[T_t\text{ induces }Z\ \wedge\ T_{t-1}\text{ does not induce }Z].
\end{aligned}
\]
Conditioned on a value of $T_{t-1}$ with $T_{t-1}$ not inducing $Z$, the query $q_t$ and the
set $G_t$ are fixed and $U_t$ is uniform on $\bits^n$, independent of $T_{t-1}$. So
$T_t=T_{t-1}\cup\{(q_t,U_t)\}$ induces $Z$ exactly when $U_t\in G_t$, with conditional
probability $|G_t|/N=g_t/N$. Conditioning on the value of
$T_{t-1}$,
\begin{multline*}
   \Pr\bigl[T_t\text{ induces }Z\ \wedge\ T_{t-1}\text{ does not induce }Z\bigr]\\
   =\Ex\Bigl[\mathbf 1\{T_{t-1}\text{ does not induce }Z\}\,\frac{|G_t|}{N}\Bigr]
   \;=\;\frac{\Ex[g_t]}{N}.
\end{multline*}
Summing over $t\in[Q]$, we get
\[
   \Pr[T_Q\text{ induces }Z]
   =\frac1N\sum_{t\le Q}\Ex[g_t]
   =\frac1N\,\Ex\Bigl[\sum_{t\le Q}g_t\Bigr].
\]
\end{proof}

\subsection{Graph Theoretic Approach to the Transcript}

In order to continue the proof, we will use a graph representation of the transcript. Let $T'$ be any arbitrary transcript. We shall call the corresponding graph a layered graph:
\begin{enumerate}
    \item Each layer consists of a bipartite graph: \begin{itemize}
        \item A level corresponds to a certain message length.
        \item Layer $i$ consists of the vertex set $\mathbb{F}_i\sqcup\mathbb{G}_i$, where $\mathbb{F}_i$ is the set of states at level $i$ that either appear as the outcome of a query to $f_i$ or as an input to $f_{i+1}$. Similarly for $\mathbb{G}_i$.
    \end{itemize}
    \item Each query made by the adversary is represented by a directed edge from $\mathbb{F}_{i-1}$ to $\mathbb{F}_{i}$, or from $\mathbb{G}_{i-1}$ to $\mathbb{G}_{i}$, for some $i$. The directed edge is labeled by the message block used. Note that since collisions are possible, there can be parallel edges with different labels.
    \item A state in $\mathbb{F}_{i}$ or $\mathbb{G}_{i}$ is reachable if and only if there is a directed path from $IV_F$ or $IV_G$, respectively, for the corresponding vertex. This means there is a sequence of $i$ message blocks such that the chaining value of $F$ (resp. $G$) corresponds to the reachable vertex.
    \item A pair of states in $\mathbb{F}_i\times\mathbb{G}_i$ is called a simultaneously-reachable state if and only if there is a path to each of its vertices such that both paths have the same label sequence. This means that the same sequence of message blocks synchronizes the pair of chaining value to this pair.
\end{enumerate}

Without loss of generality, assume the last query of the transcript is made to $F_i$ for some $i\geq 1$.

Let $T'$ be a prefix of a transcript and $i\ge0$.
A pair $(\ell,a)$, with $\ell\ge i$ and $a\in\bits^n$ is a sink of $T'$ if there are a block $\beta\in\bits^b$ and a state $b\in\bits^n$ with
   \[
      f^*_{\ell+1}(a,\beta),\,g^*_{\ell+1}(b,\beta)\in T'
      \qquad\text{and}\qquad
      f^*_{\ell+1}(a,\beta)\oplus g^*_{\ell+1}(b,\beta)=Z .
   \]
Let $P_F$ be the set of sinks, so $|P_F|\le H(T')$.
A state $u\in\bits^n$ is a \emph{source} at level $i$ if there are a sink $(\ell,a)\in P_F$ and a directed path from $(i,u)$ to $(\ell,a)$ in the layered graph of $T'$. Let $R_F$ be the set of sources at level $i$.
\begin{lemma}\label{lem:source}
$|R_F|\;\le\;|P_F|+C_F(T')\;\le\;H(T')+C(T')$.
\end{lemma}
\begin{proof}
For any vertex $v\in\mathbb{F}_j$ of the layered graph at level $j$, we write $(j,v)$ as the augmented pair representing it. A vertex of the layered graph is \emph{good} if it reaches a vertex of $P_F$ along directed paths. 
For every good vertex that is not in $P_F$ choose one outgoing edge on a path to $P_F$, and let $\Phi$ be the union of the chosen paths starting at the vertices $(i,u)$ with $u\in R_F$. 
\paragraph{$\Phi$ is a forest:} In $\Phi$, every vertex has outdegree $1$ except the sinks in $P_F$ which have outdegree 0. Every vertex reaches a sink, and the vertices of indegree $0$ are $(i,u)$ with $u\in R_F$. 
Let $C$ be a weakly connected component of $\Phi$ with $n_c$ vertices and $s$ sinks. 
Every vertex of $C$ except its sinks has outdegree $1$, so $C$ has $n_c-s$ edges. 
$C$ is a directed acyclic component. Since every vertex of $C$ has outdegree at most $1$, $C$ has no undirected cycle. 
Being weakly connected, it is a tree and has $n_c-1$ edges. 
Hence, $s=1$. 

Let $p\in P_F$ be the sink of $C$ and let $L_p$ be the number of sources of $C$, which are the vertices with indegree $0$. Take one edge entering a vertex as the canonical edge of that vertex, and the rest as merges. Let 
\[
   D_p:=\sum_{v\in C}\max\{0,(d^-(v)-1)\}.
\]
We count the edges of $C$:
\begin{enumerate}[label=(\roman*)]
    \item Counting the edges by their start vertices: every vertex of $C$ except $p$ has exactly one outgoing edge, so
\[
   |E(C)|=n_c-1 .
\]
\item Counting them by their end vertices: let $a$ and $b$ be the numbers of vertices of $C$ of indegree $1$ and of indegree at least $2$, with $n_c=L_p+a+b$.
\[
   |E(C)|=\sum_{v\in C}d^-(v)=a+b+D_p .
\]
\end{enumerate}
Thus, $n_c-1=a+b+D_p$, and comparing with $n_c=L_p+a+b$ gives $L_p=1+D_p$.
The edges entering a vertex $(j,w)$ of $\Phi$ are distinct queries to $f_j$ of $T'$ with answer $w$, so $d^-(j,w)\le k^f_j(w)$, where $k^f_j(w)$ is the number of queries to $f_j$ in $T'$ with answer $w$. Hence $\max\{0,d^-(j,w)-1\}\le\max\{0,k^f_j(w)-1\}$, the number of edges entering $w$ except for one, or $0$ if no edge is entering, and
\[
   \sum_pD_p\;\le\;\sum_j\sum_w\max\{0,k^f_j(w)-1\}\;=\;\sum_j(q^f_j-r^f_j)\;=\;C_F(T').
\]
Let $P_\Phi\subseteq P_F$ be the set of sinks of the components of $\Phi$. Since $|P_\Phi|\le|P_F|\le H(T')$, we get
\[
\begin{aligned}
   |R_F|\;&=\;\sum_pL_p\;=\;|P_\Phi|+\sum_pD_p\\
   &\le\;H(T')+C_F(T')\;\le\;H(T')+C(T').
\end{aligned}
\]
\end{proof}

Let $S_i(T')$ be the set of simultaneously-reachable states at level $i$ in $T'$, and let $S_i:=S_i(T_Q)$. Let $q_i^f,q_i^g,r_i^f,r_i^g$ and $C_i$ be those of the transcript $T_Q$. For a finite bipartite graph $S\subseteq\bits^n\times\bits^n$, we define the maximum edge density,
\[
   \delta(S):=\max_{\emptyset\ne A,B\subseteq\bits^n}\frac{|S\cap(A\times B)|}{|A|+|B|},
   \qquad
   \dmax:=\max_{i\ge0}\delta(S_i).
\]
$\delta(S)$ is half the maximum average degree of $S$, i.e. $\mathtt{mad}(S)/2$.
\begin{lemma}\label{lem:perquery}
For each good answer $u$ at the query $q_t$, let $M$, with padded blocks $m_0,\dots,m_{\ell-1},\beta\in\bits^b$, be a message through which $T_{t-1}\cup\{(q_t,u)\}$ induces $Z$. Call $u$ \emph{finalisation-last} if $q_t$ is one of the two queries $f^*_{\ell+1}(x_\ell,\beta)$ and $g^*_{\ell+1}(y_\ell,\beta)$, and \emph{internal} otherwise, and write $g_t=g^{\mathrm{fin}}_t+g^{\mathrm{int}}_t$. Then,
\begin{enumerate}[label=(\roman*)]
   \item $\sum_t g^{\mathrm{fin}}_t\le\sum_{\ell,\beta}|S_\ell\cap(A_{\ell,\beta}\times B_{\ell,\beta})|\le Q\,\dmax$, where $A_{\ell,\beta}$ is the set of $a$ such that $f^*_{\ell+1}(a,\beta)$ is a query in $T_Q$, and $B_{\ell,\beta}$ is the set of $b$ such that $g^*_{\ell+1}(b,\beta)$ is a query in $T_Q$,
   \item $g^{\mathrm{int}}_t\le C(T_{t-1})+H(T_{t-1})$ for every $t$.
\end{enumerate}
\end{lemma}
\begin{proof}
Let $T:=T_{t-1}$.
\begin{enumerate}[label=(\roman*)]
    \item {Let $u$ be a finalisation-last good answer at the query $q_t$, and let $M$ with padded blocks $m_0,\dots,m_{\ell-1},\beta$ be the chosen message. Suppose that $q_t=f^*_{\ell+1}(a,\beta)$, so $a=x_\ell$. The other queries of $M$ lie in $T$, so $g^*_{\ell+1}(b,\beta)\in T$ for $b=y_\ell$, with answer $Z\oplus u$. Hence $(a,b)\in S_\ell(T)$. Since $T\subseteq T_Q$ and $q_t\in T_t\subseteq T_Q$, we get
\[
   (a,b)\in S_\ell\cap(A_{\ell,\beta}\times B_{\ell,\beta}).
\]
If the $t^{th}$ query is compatible with being a finalisation-last query,
then the map $(t,u)\mapsto(\ell,\beta,a,b)$ is injective. At fixed $t$, the map $u\mapsto b$ is injective because $b$ determines the answer $Z\oplus u$ of $g^*_{\ell+1}(b,\beta)$. Thus,
\[
   \sum_tg^{\mathrm{fin}}_t\le\sum_{\ell,\beta}|S_\ell\cap(A_{\ell,\beta}\times B_{\ell,\beta})|.
\]
If the $t^{th}$ query is $g^*_{\ell+1}(b,\beta)$, the same argument applies with the two lanes exchanged. 
We have
\begin{multline*}
   \sum_{\ell,\beta}|S_\ell\cap(A_{\ell,\beta}\times B_{\ell,\beta})|\;\le\;\sum_{\ell,\beta}\delta(S_\ell)\,(|A_{\ell,\beta}|+|B_{\ell,\beta}|)\\
   \;\le\;\dmax\sum_{\ell,\beta}(|A_{\ell,\beta}|+|B_{\ell,\beta}|)\;\le\;Q\,\dmax.
\end{multline*}
The last inequality holds because every query $f^*_{\ell+1}(a,\beta)$ (resp. $g^*_{\ell+1}(b,\beta)$) lies in exactly one $A_{\ell,\beta}$ (resp. $B_{\ell,\beta}$).}

\item {Let the padded message $M$ be the sequence of padded blocks 
$m_0,\dots,m_{\ell-1},\beta$. Let $u$ be an internal good answer at the $t^{th}$ query at level $i\leq \ell$, with message block $m_{i-1}$, such that $T_{t-1}\cup \{(q_t,u)\}$ induces $M$ as the preimage of $Z$.
Suppose that $q_t=f_i(x,m)$. Then, $x=x_{i-1}$, $m=m_{i-1}$ and $x_i=u$. The queries $f_{j+1}(x_j,m_j)$ for $i\le j<\ell$ and the final query $f^*_{\ell+1}(x_\ell,\beta)$ are in $T$. The query $g^*_{\ell+1}(y_\ell,\beta)$ is in $T$ with answer $Z\oplus f^*_{\ell+1}(x_\ell,\beta)$. Hence $(\ell,x_\ell)$ is a sink of $T$ at the block $\beta$, and $u$ is a source at level $i$ for $T$. By Lemma~\ref{lem:source},
\[
   g^{\mathrm{int}}_t\;\le\;|R_F|\;\le\;C(T)+H(T).
\]
If $q_t=g_i(y,m)$, the same argument applies with the two lanes exchanged.}
\end{enumerate}
\end{proof}

\begin{lemma}\label{lem:exp}
\begin{enumerate}[label=(\roman*)]
   \item $\delta(S_i)\le\delta(S_{i-1})+C_i/4$ for every $i\ge1$, hence $\dmax\le\frac12+\frac{C(T_Q)}4$.
   \item $\Ex[C(T_{t-1})]\le\frac{(t-1)(t-2)}{2N}$ and $\Ex[H(T_{t-1})]\le\frac{(t-1)(t-2)}{2N}$ for every $t\ge1$.
   \item $\Ex[\dmax]\le\frac12+\frac{Q(Q-1)}{8N}$.
\end{enumerate}
\end{lemma}
\begin{proof}
(i) Let $d:=\delta(S_{i-1})$ and $D:=\delta(S_i)$. Let $A,B\subseteq\bits^n$ attain $D$, and put $v:=|A|+|B|$ and $e:=|S_i\cap(A\times B)|=Dv$. For each block $m\in\bits^b$ let $S_m$ be the set of pairs $(x',y')\in S_{i-1}$ such that $f_i(x',m)\in A$ and $g_i(y',m)\in B$. Every pair $(a,b)\in S_i\cap(A\times B)$ is of the form $(f_i(x',m),g_i(y',m))$ for some $m$ and some $(x',y')\in S_m$. Hence
\[
   e\le\sum_m|S_m|.
\]
Let $v_m$ be the number of vertices of $S_{i-1}$ incident to an edge of $S_m$. Since $S_m\subseteq S_{i-1}$,
\[
   |S_m|\le\delta(S_m)\,v_m\le d\,v_m,
\]
and so $e\le d\sum_m v_m$. Every such vertex is an input $(x',m)$ of a query to $f_i$ with answer in $A$, or an input $(y',m)$ of a query to $g_i$ with answer in $B$. For distinct $m$ these inputs are distinct. Hence
\[
   \sum_m v_m\le\sum_{a\in A}k^f_i(a)+\sum_{b\in B}k^g_i(b),
\]
where $k^f_i(a)$ is the number of queries to $f_i$ with answer $a$ and $k^g_i(b)$ is defined in the same way. Since $\sum_a k^f_i(a)=q^f_i$ and $k^f_i(a)\ge1$ for exactly $r^f_i$ values of $a$,
\[
   \sum_{a\in A}k^f_i(a)\;\le\;|A|+\sum_a\max\{0,k^f_i(a)-1\}\;=\;|A|+q^f_i-r^f_i,
\]
and similarly for $B$. Thus $\sum_mv_m\le v+C_i$ and $Dv\le d(v+C_i)$. If $D\le d$, the claim holds. Otherwise, $e\le|A||B|\le v^2/4$ gives $v\ge4D>4d$, and then
\[
   D\;\le\;d\Bigl(1+\frac{C_i}{v}\Bigr)\;\le\;d+\frac{dC_i}{4D}\;\le\;d+\frac{C_i}{4}.
\]
Since $\delta(S_0)=\frac12$, induction on $i$ gives $\dmax\le\frac12+\frac{C(T_Q)}4$.

(ii) Fix $s\ge1$ and condition on $T_{s-1}$. The answer $U_s$ is uniform on $\bits^n$ and independent of $T_{s-1}$. At most $s-1$ queries of $T_{s-1}$ lie in the lane and at the level of $q_s$. Each of them fixes one value of $U_s$ for which $C(T_s)>C(T_{s-1})$. Hence
\[
   \Pr[C(T_s)>C(T_{s-1})\mid T_{s-1}]\le\frac{s-1}{N},
\]
so $\Ex[C(T_s)-C(T_{s-1})]\le(s-1)/N$. Summing over $s=1,\dots,t-1$ gives $\Ex[C(T_{t-1})]\le\frac{(t-1)(t-2)}{2N}$. The argument for $H$ is the same. If $q_s$ is a query at level $\ell+1$ and block $\beta$, then $H(T_s)>H(T_{s-1})$ happens only through earlier opposite-lane queries at the same level and block. Each of them fixes one value of $U_s$ by the XOR equation. Hence $\Ex[H(T_s)-H(T_{s-1})]\le(s-1)/N$ and $\Ex[H(T_{t-1})]\le\frac{(t-1)(t-2)}{2N}$.

(iii) By (i), $\dmax\le\frac12+\frac{C(T_Q)}4$. Taking expectations and using (ii) with $t=Q+1$ gives $\Ex[\dmax]\le\frac12+\frac{Q(Q-1)}{8N}$.
\end{proof}

\begin{proof}[Proof of Theorem~\ref{thm}]
By Lemma~\ref{lem:id},
\[
   \Pr[T_Q\text{ induces }Z]\;=\;\frac1N\,\Ex\Bigl[\sum_{t\le Q}g_t\Bigr].
\]
By Lemma~\ref{lem:perquery}, $g_t=g^{\mathrm{fin}}_t+g^{\mathrm{int}}_t$ with $\sum_{t\le Q}g^{\mathrm{fin}}_t\le Q\,\dmax$ and $g^{\mathrm{int}}_t\le C(T_{t-1})+H(T_{t-1})$ for every $t\le Q$. By Lemma~\ref{lem:exp}(ii),
\begin{multline*}
   \Ex\Bigl[\sum_{t\le Q}g_t\Bigr]\;\le\;Q\,\Ex[\dmax]+\sum_{t\le Q}\frac{(t-1)(t-2)}{N}\\
   \;\le\;\frac Q2+\frac{Q^2(Q-1)}{8N}+\frac{Q(Q-1)(Q-2)}{3N}.
\end{multline*}
Dividing by $N$ and using Lemma~\ref{lem:id},
\begin{multline*}
   \Pr[T_Q\text{ induces }Z]\;\le\;\frac{Q}{2N}+\frac{Q^2(Q-1)}{8N^2}+\frac{Q(Q-1)(Q-2)}{3N^2}\\
   \leq \frac{Q}{2N}+\frac{11\,Q^2(Q-1)}{24N^2}.
\end{multline*}
\end{proof}

\section{Using Davies-Meyer Compression Functions}\label{sec:dm}

Real-world HAIFA hash functions can use the Davies--Meyer construction to build a compression function from an ideal cipher as
\[
   h(a,m)=E_m(a)\oplus a .
\]
This construction is easily differentiable from an ideal compression function: it has fixed points that can be easily constructed using inverse queries. Thus, Theorem~\ref{thm} is not directly applicable to these instances of HAIFA. However, a careful look at the proof of Theorem~\ref{thm} shows that we rarely use the uniformity of the ideal compression function. Rather, what we need is a bound on the expected number of collisions, and a subtle property that resembles preimage resistance but is not quite the same. In fact, the proof uses something closer to preimage awareness, where we expect that it is hard for the adversary to find a useful hash value for which no preimage is known.

With these observations, we also observe that a forward ideal cipher query just leaks one input--output pair of the Davies--Meyer compression function, and is no different from querying the compression function directly, except for a small error term that corresponds to sampling without replacement. The same applies to forward ideal cipher queries that correspond to finalisation queries. The main obstacle is inverse finalisation queries. When asking for a forward ideal cipher query, the adversary commits the input to the compression function, which in turn commits the component of the layer graph in which the adversary operates. On the other hand, when performing the inverse query, the answer is an input to the compression function and is not controlled by the adversary. In principle, this answer has the potential to collide with one of multiple independent components of the layer graph. When the adversary makes an inverse $F$-type finalization query with key that corresponds to $\beta$ and $l+1$, with ciphertext $c$, the set of good answers includes every answer that satisfies that $v\oplus c\oplus Z$ is in the transcript, corresponding to a reachable vertex from $IV_F$ and a part of a simultaneously reachable pair, for any $v$ that is the output of a query to $g^{*}_{l+1}(v',\beta)$. Different $\beta, l$ and $c$ give a different such set. Lemma~\ref{lem:xor} establishes an upper bound on the expected value of the maximum size of such set. The first step is to see that each query can at most add one value to any of the following four sets: the sets of finalization outputs of $F$ and $G$ and the sets of candidate internal values of $F$ and $G$.

\subsection{Details}
Theorem~\ref{thm} extends to the case in which the compression functions are instantiated with the Davies-Meyer construction from ideal ciphers. Let \(E^F\) and \(E^G\) be independent ideal ciphers on \(n\)-bit blocks over a key space \(\mathcal K\), and let
\[
   \iota\colon \{1,2,\dots\}\times\bits^b\longrightarrow\mathcal K
\]
be injective. Let
\[
\begin{gathered}
   f_i(x,m):=E^F_{\iota(i,m)}(x)\oplus x,\\
   g_i(y,m):=E^G_{\iota(i,m)}(y)\oplus y .
\end{gathered}
\]
Let \(\iota^*\colon \{1,2,\dots\}\times\bits^b\to\mathcal K\) be injective with image disjoint from the image of \(\iota\), and let
\[
   f^*_i(x,m):=E^F_{\iota^*(i,m)}(x)\oplus x,\qquad
   g^*_i(y,m):=E^G_{\iota^*(i,m)}(y)\oplus y .
\]
The adversary may query \(E^F,E^G\) and their inverses. The transcript \(T_Q\) is the set of ideal cipher queries, converted into compression queries by XORing the plaintext and ciphertext. Queries to keys outside \(\operatorname{im}\iota\cup\operatorname{im}\iota^*\) are ignored. For \(k\in\mathcal K\), let \(r_k\) be the number of queries with key \(k\) in \(T_Q\).

For a transcript \(T\) let
\[
\begin{aligned}
   U(T)&:=\{IV_F\}\cup\{\text{answers of queries to }f_i\text{ in }T\},\\
   V^*(T)&:=\{\text{answers of queries to }g^*_i\text{ in }T\},\\
   V(T)&:=\{IV_G\}\cup\{\text{answers of queries to }g_i\text{ in }T\},\\
   U^*(T)&:=\{\text{answers of queries to }f^*_i\text{ in }T\},
\end{aligned}
\]
and for \(t\ge0\), \(z\in\bits^n\) let
\[
   L_t(z):=|U(T_t)\cap(V^*(T_t)\oplus z)|+|V(T_t)\cap(U^*(T_t)\oplus z)|,
   \qquad
   L^*_t:=\max_{z\in\bits^n}L_t(z),
\]
where \(V\oplus z:=\{v\oplus z:v\in V\}\).

\begin{lemma}\label{lem:xor}
For every \(0\le t\le Q\),
\[
   \Ex[L^*_t]\;\le\;\ln N+\frac{(e-1)t(t+1)}{2(N-Q)}.
\]
\end{lemma}
\begin{proof}
Since \(U^*(T_0)=V^*(T_0)=\emptyset\), we have \(L_0(z)=0\) for every \(z\).

Fix \(z\in\bits^n\) and \(1\le s\le t\), and condition on \(T_{s-1}\).
A query to a key outside \(\operatorname{im}\iota\cup\operatorname{im}\iota^*\) is ignored and has no effect. Otherwise, the query adds one compression function point to the transcript, which adds at most one element to exactly one of \(U,V,U^*,V^*\). Hence \(L_s(z)-L_{s-1}(z)\in\{0,1\}\). If the new element is an answer \(u\) of a query to \(f_i\), it increases \(L_s(z)\) only if \(u\in V^*(T_{s-1})\oplus z\), and similarly for the other three sets with different roles. If the \(s^{th}\) query is to \(E^F_k(x)\), the returned ciphertext is uniform over the \(N-r_k\) unused ciphertexts. If the query is to \((E^F_k)^{-1}(c)\), the returned plaintext is uniform over the \(N-r_k\) unused plaintexts. In either case, the queried compression value takes every value in \(\bits^n\) with conditional probability at most \(1/(N-r_k)\le1/(N-Q)\). The same applies to queries to \(E^G\). Each of the four sets has at most \(s\) elements, so a union bound gives
\begin{equation}\label{eqn:1}
   \Pr[L_s(z)>L_{s-1}(z)\mid T_{s-1}]\le\frac{s}{N-Q}.
\end{equation}
Let \(\Delta_s:=L_s(z)-L_{s-1}(z)\in\{0,1\}\). Since \(e^{\Delta_s}=1+(e-1)\Delta_s\),
\begin{equation}\label{eqn:2}
   \Ex[e^{\Delta_s}\mid T_{s-1}]
   =1+(e-1)\Pr[\Delta_s=1\mid T_{s-1}]
   \le 1+\frac{(e-1)s}{N-Q}
   \le\exp\Bigl(\frac{(e-1)s}{N-Q}\Bigr).
\end{equation}
Because \(e^{L_t(z)}=\prod_{s=1}^t e^{\Delta_s}\) and \(L_0(z)=0\), the tower property gives
\begin{equation}\label{eqn:3}
   \Ex[e^{L_t(z)}]\le\exp\Bigl(\frac{(e-1)t(t+1)}{2(N-Q)}\Bigr).
\end{equation}
Finally \(e^{L^*_t}=\max_z e^{L_t(z)}\le\sum_z e^{L_t(z)}\), so summing over the \(N\) values of \(z\) and applying Jensen's inequality,
\begin{equation}\label{eqn:4}
   \Ex[L^*_t]\le\ln\Ex[e^{L^*_t}]\le\ln N+\frac{(e-1)t(t+1)}{2(N-Q)}.
\end{equation}
\end{proof}

\begin{corollary}\label{cor:dm}
For every deterministic adaptive adversary making at most \(Q<N\) distinct ideal cipher queries (queries that are inverse of each other are only counted the first time), including the queries needed to verify its output,
\begin{multline*}
   \Pr[\mathcal A^{E^F,E^G}\Rightarrow M\land F(M)\oplus G(M)=Z]\\
   \le\frac{Q}{2(N-Q)}+\frac{Q^2(Q-1)}{8(N-Q)^2}+\frac{Q(Q-1)(Q-2)}{6(N-Q)^2}\\
   \qquad+\frac{Q\ln N}{N-Q}+\frac{(e-1)Q(Q-1)(Q+1)}{6(N-Q)^2}.
\end{multline*}
\end{corollary}
\begin{proof}
We follow the proof of Theorem~\ref{thm} and adjust where the ideal cipher changes the constants. Conditioned on a transcript \(T_{t-1}\) with at most \(Q\) queries, consider a fresh query at a key \(k\in\operatorname{im}\iota\cup\operatorname{im}\iota^*\), with \(r_k\le Q\) ideal cipher points already queried with key \(k\). If the query is to \(E^F_k(x)\), the returned ciphertext is uniform over the \(N-r_k\) unused ciphertexts. If the query is to \((E^F_k)^{-1}(c)\), the returned plaintext is uniform over the \(N-r_k\) unused plaintexts. In either case, the queried compression function value is the missing value XOR a known constant, so for every \(u\in\bits^n\),
\begin{equation}\label{eq:dm-point}
   \Pr[U_t=u\mid T_{t-1}]\le \frac1{N-r_k}\le \frac1{N-Q}.
\end{equation}
The same bound applies to any earlier answer in the same lane and level and to any value \(Z\oplus v_s\) determined by an earlier opposite-lane answer.

Let \(g_t\) be the number of unused good answers to the \(t^{th}\) query for which \(T_t\) induces \(Z\), and let \(g_t=0\) if \(T_{t-1}\) already induces \(Z\). Splitting the event that \(T_t\) induces \(Z\) according to whether \(T_{t-1}\) does, and using \eqref{eq:dm-point} conditioned on \(T_{t-1}\), gives
\begin{equation}\label{eq:dm-firsthit}
   \Pr[T_Q\text{ induces }Z]\le\frac1{N-Q}\,\Ex\Bigl[\sum_{t\le Q}g_t\Bigr].
\end{equation}
This is the proof of Lemma~\ref{lem:id} with \(1/(N-r_k)\) in place of \(1/N\).

We split \(g_t=g^{\mathrm{int}}_t+g^{\mathrm{fin,fwd}}_t+g^{\mathrm{fin,inv}}_t\) as in Lemma~\ref{lem:perquery}, where the finalisation-last answers are counted in the last two terms according to whether the \(t^{th}\) query is forward or inverse. An answer is \emph{finalisation-last} if some witness message has the queried point among its two finalisation queries, and it is \emph{internal} otherwise.

For an internal good answer, the compression function query is an entry \(f_i(x,m)=u\) or \(g_i(y,m)=u\) of the transcript, and the proof of Lemma~\ref{lem:perquery}(ii) applies verbatim, giving
\[
   g^{\mathrm{int}}_t\le |R_F|\le C(T_{t-1})+H(T_{t-1})
\]
and symmetrically on \(G\). For a finalisation-last answer to a forward query, the compression function query is a finalisation query \(f^*_{\ell+1}(a,\beta)\) with input \(a\in A_{\ell,\beta}\), and the argument of Lemma~\ref{lem:perquery}(i) applies verbatim:
\[
   \sum_tg^{\mathrm{fin,fwd}}_t\le\sum_{\ell,\beta}|S_\ell\cap(A_{\ell,\beta}\times B_{\ell,\beta})|\le Q\,\dmax.
\]
For a finalisation-last answer to an inverse query, suppose without loss of generality that the \(t^{th}\) query is \((E^F_{\iota^*(\ell+1,\beta)})^{-1}(c)\). Its answer is a plaintext \(a\), so the compression function query is \(f^*_{\ell+1}(a,\beta)=c\oplus a\). Let \(g^*_{\ell+1}(b,\beta)=v\in T_{t-1}\) be the other finalisation query of a witness message \(M\). Then \((c\oplus a)\oplus v=Z\), that is \(a=v\oplus(c\oplus Z)\), and \(v\in V^*(T_{t-1})\). Also \(x_\ell=a\), so \(a\) is reachable from \(IV_F\) at level \(\ell\) in \(T_{t-1}\), hence \(a\in U(T_{t-1})\). Thus, the good answers \(a\) lie in \(U(T_{t-1})\cap(V^*(T_{t-1})\oplus z)\) for \(z:=c\oplus Z\), and
\[
   g^{\mathrm{fin,inv}}_t\le L_{t-1}(z)\le L^*_{t-1}.
\]
For a query to \((E^G_{\iota^*(\ell+1,\beta)})^{-1}(c)\) the same argument with the lanes exchanged gives \(g^{\mathrm{fin,inv}}_t\le|V(T_{t-1})\cap(U^*(T_{t-1})\oplus z)|\le L^*_{t-1}\), because \(w\mapsto w\oplus z\) is a bijection. Hence \(g^{\mathrm{fin,inv}}_t\le L^*_{t-1}\) for every \(t\).

The deterministic bound \(\dmax\le\frac12+\frac{C(T_Q)}4\) of Lemma~\ref{lem:exp}(i) holds verbatim. For the expectations, the argument of Lemma~\ref{lem:exp}(ii) uses only \eqref{eq:dm-point}: at the \(s^{th}\) query, each earlier entry in the same lane and level fixes at most one value of the answer that increases \(C\), and each earlier opposite-lane entry at the same level and block fixes at most one value of the answer that increases \(H\). Hence,
\[
   \Ex[C(T_{t-1})+H(T_{t-1})]\le\frac{(t-1)(t-2)}{2(N-Q)}
\]
and in particular \(\Ex[C(T_Q)]\le\frac{Q(Q-1)}{2(N-Q)}\). Therefore
\[
\begin{aligned}
   \Ex\Bigl[\sum_{t\le Q}g^{\mathrm{int}}_t\Bigr]&\le\frac{Q(Q-1)(Q-2)}{6(N-Q)},\\
   \Ex\Bigl[\sum_{t\le Q}g^{\mathrm{fin,fwd}}_t\Bigr]&\le Q\,\Ex[\dmax]\le\frac Q2+\frac{Q^2(Q-1)}{8(N-Q)},\\
   \Ex\Bigl[\sum_{t\le Q}g^{\mathrm{fin,inv}}_t\Bigr]&\le\sum_{t\le Q}\Ex[L^*_{t-1}]\le Q\ln N+\frac{(e-1)Q(Q-1)(Q+1)}{6(N-Q)}
\end{aligned}
\]
by Lemma~\ref{lem:xor}. Adding the three bounds and using \eqref{eq:dm-firsthit},
\begin{multline*}
   \Pr[T_Q\text{ induces }Z]\le\frac{Q}{2(N-Q)}+\frac{Q^2(Q-1)}{8(N-Q)^2}+\frac{Q(Q-1)(Q-2)}{6(N-Q)^2}\\
   +\frac{Q\ln N}{N-Q}+\frac{(e-1)Q(Q-1)(Q+1)}{6(N-Q)^2}.
\end{multline*}
\end{proof}

\section*{Disclosure}

The ideas and proof of Theorem~\ref{thm} in this manuscript were manually developed by the author during 2025 and 2026. In particular, this work started during a visit to Radboud University, hosted by Bart Mennink.

In December 2026, the author used the Open Math OS platform\footnote{https://www.openmathmodel.org} to verify the proof and generate a Lean certificate for Theorem~\ref{thm} (and later Corollary~\ref{cor:dm}). DeepSeek v4.1 identified a counting gap in Lemma~\ref{lem:source} and proposed a standard graph-theoretic fix. A Kimi K3 agent autoformalised the different lemmas, and a DeepSeek v4.1 Flash agent assembled and checked the complete Lean proof. The Lean packages and the live version of the paper are available at: \url{https://github.com/mustafa-khairallah/Into-the-Graph-Verse/}

Afterwards, the author developed a proof for the DM case (Corollary~\ref{cor:dm}). The proof needed the upper bound on the expected number of hits in the backward direction during finalization (Lemma~\ref{lem:xor}). The author queried DeepSeek v4.1 Flash, which suggested using the exponential moment.

\section*{Acknowledgment} This work was partially supported by the Wallenberg AI, Autonomous Systems and
Software Program (WASP) funded by the Knut and Alice Wallenberg Foundation. The author thanks these colleagues for discussions of varying depth: Bart Mennink, Ashwin Jha, Mario Marhuenda Béltran, Sougata Mandal, and César Matheus.

\bibliographystyle{alphaurl}
\bibliography{haifa-xor}

\end{document}